\documentclass[unnumbered]{trbunofficial}
\begin{document}



\title{Real-World Deployment and Evaluation of Roadside Infrastructure-Enabled C-V2X Hazard Warning and Speed Advisory System on Rural Roadways: A Case Study}

\TRBauthor*{Zakia Zaman, Ph.D. Student}{Department of Civil, Construction, and Environmental Engineering, The University of Alabama}{zzaman2@crimson.ua.edu}[Tuscaloosa, AL 35487-0288]

\TRBauthor{Suhala Rabab Saba, Ph.D. Student}{Department of Civil, Construction, and Environmental Engineering, The University of Alabama}{ssaba@crimson.ua.edu}[Tuscaloosa, AL 35487-0288]

\TRBauthor{Sagar Dasgupta, Ph.D.}{Department of Civil, Construction, and Environmental Engineering, The University of Alabama}{sdasgupta@ua.edu}[Tuscaloosa, AL 35487-0288]

\TRBauthor{Md Wasiul Haque, Ph.D. Student}{Department of Civil, Construction, and Environmental Engineering, The University of Alabama}{mhaque16@crimson.ua.edu}[Tuscaloosa, AL 35487-0288]

\TRBauthor{Mizanur Rahman, Ph.D.}{Department of Civil, Construction, and Environmental Engineering, The University of Alabama}{mizan.rahman@ua.edu}[Tuscaloosa, AL 35487-0288]

\TRBauthor{Nathan Huynh, Ph.D.}{Department of Civil and Environmental Engineering, University of Nebraska-Lincoln}{nathan.huynh@unl.edu}[Lincoln, Nebraska 68588]

\TRBauthor{Li Zhao, Ph.D}{Department of Civil and Environmental Engineering, University of Nebraska-Lincoln}{lizhao@unl.edu}[Lincoln, Nebraska 68588]

\TRBauthor{Mehmet C. Vuran, Ph.D.}{School of Computing, University of Nebraska-Lincoln}{mcv@unl.edu}[Lincoln, Nebraska 68588]

\TRBauthor{Qiang Liu, Ph.D.}{School of Computing, University of Nebraska-Lincoln}{qiang.liu@unl.edu}[Lincoln, Nebraska 68588]

\TRBauthor{Eren Erman Ozguven, Ph.D.}{Department of Civil and Environmental Engineering, FAMU-FSU College of Engineering}{eozguven@eng.famu.fsu.edu}[Tallahassee, FL, 32311]

\AuthorHeaders{Zaman, Saba, Dasgupta, Haque, Rahman, Huynh, Zhao, Vuran, Liu, and Ozguven}




\maketitle

\section{Abstract}
\hfill\break%
\noindent\textbf{Objectives:}~ Adverse weather and roadway hazards are substantial contributors to crashes on rural roadways involving commercial motor vehicles (CMVs), where drivers cannot fully perceive the effects of inclement weather on pavement condition, reduced visibility, traffic dynamics, and unexpected wildlife crossings. This study has two objectives: (i) implementing a real-world deployment framework for an infrastructure-enabled hazard warning and speed advisory system (HWSA) for connected CMVs to detect weather, wildlife, and traffic conditions and broadcast warnings with speed advisories to approaching drivers via Cellular Vehicle-to-Everything (C-V2X) PC5 communication; (ii) evaluating the reliability of the C-V2X PC5 sidelink following HWSA application requirements in a rural setting.

\hfill\break%
\noindent\textbf{Methods:}~ An end-to-end pipeline utilizing real-time measurements from a road-friction sensor, a visibility sensor, and an AI-enabled camera to an edge computer, which analyzes weather and hazard risk, and computes an advisory speed. A C-V2X roadside unit encodes this information as an SAE J2735 Traveler Information Message (TIM) and broadcasts over C-V2X PC5 sidelink to a connected CMV, which generates a driver-facing warning. The system was deployed and evaluated on a rural roadway along Jack Warner Parkway in Tuscaloosa, Alabama, across multiple field experiments. Logged field data were analyzed for packet delivery ratio, packet loss, latency, and message content accuracy. 

\hfill\break%
\noindent\textbf{Findings:}~ The HWSA application was successfully deployed, maintaining reliable communication up to 500m, with reception governed primarily by roadway geometry and dense roadside vegetation. Message transmission exhibited maximum latency below 22ms and message content accuracy of 99.96\%. 

\hfill\break%
\noindent\textbf{Novelty:}~ This study presents a real-world HWSA deployment framework for connected CMVs and lessons on whether the C-V2X PC5 sidelink meets reliability requirements for broadcasting advisories on rural roadways.

\hfill\break%
\noindent\textbf{Practical Applications:}~ These findings provide transportation agencies with a practical framework for deploying C-V2X-based roadside advisory systems on rural corridors, with benchmarks for communication range and effort required for end-to-end deployment.
\newpage

\section{Introduction}\label{sec:intro}

Adverse road and weather conditions impose a persistent and substantial safety burden on the roadways of the United States, particularly for commercial motor vehicles (CMVs) operating on rural corridors. In 2024, 5,340 people were killed and an estimated 161,201 people were injured in traffic crashes involving large trucks. Of those killed, approximately 70\% were occupants of other vehicles.\cite{NHTSA_Crashes_2024} The rural-road context is also important for CMV safety. In 2023, 55\% of fatal traffic crashes involving large trucks occurred in rural areas.\cite{NHTSA_LargeTrucks_2023} These statistics demonstrate that CMV crashes affect not only commercial drivers and motor carriers but also other roadway users who may experience severe consequences when involved in a collision with a large truck.

The safety implications of adverse conditions are especially important for CMVs because large trucks and buses have long stopping distances, which increase further under rain, snow, or ice.\cite{FMCSA_HazardousWeather_2022} Federal regulations require CMV drivers to exercise extreme caution and reduce their speed when snow, ice, fog, rain, smoke, or other conditions adversely affect visibility or traction.\cite{eCFR_39214} FMCSA guidance similarly recommends reducing normal operating speed by approximately one-third on wet roads and by one-half or more on snow-covered roads, while increasing following distance according to pavement, visibility, traffic, and weather conditions.\cite{FMCSA_TooFast_2015,FMCSA_FollowingDistance_2015} However, the appropriate response depends on conditions at the specific roadway location, which may not be known to a driver before reaching the affected segment.

Road weather creates this uncertainty by simultaneously affecting pavement friction, visibility, vehicle maneuverability, and prevailing traffic speeds. FHWA estimates that, during an average year, more than 3,400 fatal crashes, 191,000 injury crashes, and 550,000 property-damage-only crashes occur under adverse atmospheric weather conditions.\cite{FHWA_RoadWeatherImpacts_2025} Approximately 75\% of weather-related crashes occur on wet pavement, where reduced tire--pavement friction can limit braking and vehicle control.\cite{FHWA_RainFlooding_2024,FHWA_PavementFriction_2010} Rural roadways may also be affected by unexpected wildlife intrusions. FHWA estimates that between one and two million collisions with large animals occur annually in the United States and reports that approximately 89\% of wildlife--vehicle collisions occur on two-lane roads.\cite{FHWA_WVC_2008} These combined hazards are difficult for a CMV driver to perceive and integrate in sufficient time, particularly when limited sight distance, roadway curvature, vegetation, darkness, or adverse weather obscures the affected roadway segment.

Many crashes associated with these conditions may be mitigated by providing drivers with timely and location-specific hazard information before they enter the affected roadway segment. Traditionally, roadside advisories have been provided through static warning signs and dynamic message signs. Although these devices are useful for conveying general or recurring information, they communicate at fixed roadway locations and may not provide individualized information directly within the vehicle. Their effectiveness may also be constrained by limited sight distance, vegetation, weather, or the driver's attention at the sign location. Connected vehicle technology provides an alternative mechanism through which detected roadway conditions, hazard warnings, and advisory speeds can be transmitted directly to an approaching CMV and displayed inside the vehicle with sufficient distance for the driver to respond.

Cellular Vehicle-to-Everything (C-V2X) communication, standardized by the Third Generation Partnership Project (3GPP) across LTE-V2X beginning with Release 14 and NR-V2X beginning with Release 16, supports communication between vehicles and roadside infrastructure.\cite{miao2021pc5,can2025real} C-V2X provides two complementary communication interfaces. The Uu interface supports network-based communication through cellular infrastructure, while the PC5 sidelink supports direct radio-to-radio communication between nearby devices without requiring access to a cellular network. The direct and low-latency characteristics of PC5 make it relevant to safety-related infrastructure-to-vehicle applications, particularly on rural roadways where continuous cellular coverage cannot always be assumed.

Connected vehicle and roadside infrastructure applications commonly use the SAE J2735 message set to encode and exchange safety and mobility information.\cite{saej2735-202007} SAE J2945/1B further defines safety-communication system requirements applicable to non-light-duty vehicles, including large trucks.\cite{SAE_J2945_1B_2024} SAE J2735 includes the Basic Safety Message for periodic vehicle-state communication, the Signal Phase and Timing Message for traffic-signal information, and the Traveler Information Message (TIM) for roadway advisories, warnings, restrictions, and recommended speeds. TIM event descriptions are represented through International Traveler Information Systems phrase codes defined by SAE J2540/2.\cite{SAE_J2540_2_2020,yoseph2020infrastructure} These standardized messages allow roadside systems to transmit machine-readable hazard information that can be interpreted consistently by an equipped CMV.

The Wyoming Department of Transportation Connected Vehicle Pilot demonstrated the use of Dedicated Short Range Communication to provide weather and roadway advisories to truck drivers through TIMs along the Interstate 80 freight corridor.\cite{english2023connected} TIMs have also been applied to work-zone warnings and other roadside safety alerts.\cite{licv2x-urban} Pilot programs and field studies in Taiwan, mainland China, Japan, Australia, South Korea, Europe, and the United States have evaluated C-V2X or related V2X technologies for collision warnings and cooperative safety applications.\cite{miao2021pc5,maglogiannis2021experimental,zagajac2018c,zhang2023implementation} However, much of the existing work has focused on communication performance, individual warning applications, or vehicle-to-vehicle information exchange. Limited evidence is available on an end-to-end, sensor-actuated system that jointly measures pavement friction, visibility, traffic conditions, and wildlife presence; computes an advisory speed; converts the detected condition into a standardized TIM; broadcasts the message through C-V2X PC5; and presents the warning to a CMV driver under real-world rural roadway conditions.

This paper presents the real-world deployment and evaluation of an infrastructure-sensing-enabled hazard warning and speed advisory system (HWSA) applciation for connected CMVs using C-V2X communication. The contributions of this study are twofold: (i) a real-world deployment framework of HWSA application for connected CMVs that uses infrastructure-based multi-sensor data to detect weather, wildlife, traffic, and road surface conditions, and broadcasts warnings along with speed advisories to approaching drivers via C-V2X PC5 communication; and (ii) a real-world evaluation of the reliability of C-V2X PC5 sidelink following HAWS application requirements for broadcasting such advisory messages in a rural roadway settings.


The remainder of this paper is structured as follows. The following section describes the deployment framework for the connected advisory system, including the system architecture, testbed, roadside sensing infrastructure, in-vehicle equipment, software framework, advisory-speed calculation, and evaluation methodology. The subsequent section presents and discusses the field-test results. The final section summarizes the principal findings, practical implications, study limitations, and directions for future deployment and evaluation.

\section{Hazard Warning and Speed Advisory System Deployment Framework}
In this section, we describe the framework and real-world deployment of the C-V2X- and sensing-enabled hazard warning and speed advisory system (HWSA). The advisory system computes a weather-, road-condition-, and hazard-based advisory speed from the sensor measurements and broadcasts the information as a standards-compliant SAE J2735 Traveler Information Message (TIM) over C-V2X PC5 sidelink by utilizing Vehicle-to-Infrastructure (V2I) communication to an approaching C-V2X-equipped commercial motor vehicle. The CMV driver is then shown an advisory message based on the broadcast information. The subsections below describe the system architecture, test site description, the roadside and in-vehicle hardware setup, the hazard and advisory speed computation, the roadside unit application that builds and broadcasts TIM, and the on-board unit application that receives TIM and generates the advisory display to be shown to the driver. 

\subsection{System Architecture}
\begin{figure}[htbp]
  \centering
  \includegraphics[width=0.6\linewidth,keepaspectratio]{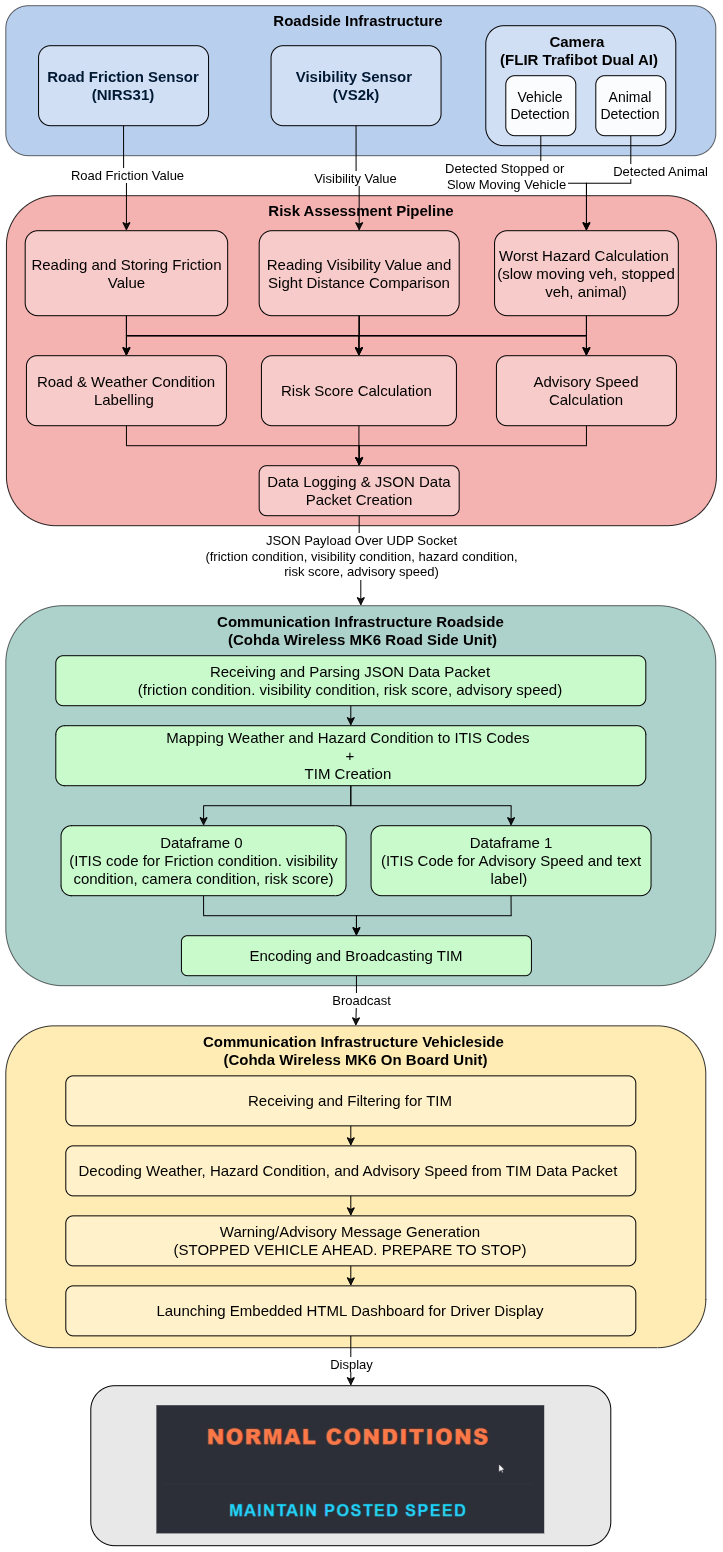}
  \caption{Hazard Warning and Speed Advisory System Framework for Real-Time Processing}\label{fig:workflow}
\end{figure}

The hazard warning and speed advisory system (HWSA) consists of a four-stage workflow as shown in Figure ~\ref{fig:workflow}. The system starts with three roadside sensors operating in parallel. The road friction sensor NIRS31 reports the surface friction value, the visibility sensor VS2k gives a visibility value in the current weather condition and the FLIR Trafibot Dual AI camera performs AI based detection to detect the presence of any stopped or slow-moving vehicle or animal on the roadway. The real-time sensor measurements are sent to the Intel NUC device for performing further computation. The Intel NUC edge computer, following a real-time risk assessment pipeline, parses the sensor data, assigns road-surface and weather condition labels based on the road friction value and the visibility distance value, and performs calculations to detect the most critical hazard among stopped, slow-moving vehicle and animal detected from the camera feed. The risk calculation pipeline also computes a risk score, risk level, and derives an advisory speed. The resulting parameters are logged and assembled into a JSON data packet which is transmitted to the roadside communication unit. The roadside communication unit, a Cohda Wireless MK6 Road Side Unit (RSU) is responsible for receiving the JSON data packet and further processing. The weather, hazard condition and the advisory speed is then constructed into a standard-compliant SAE J2735 Traveler Information Message and broadcast over C-V2X PC5 Sidelink. 

The TIM broadcast is received by the incoming vehicle equipped with a Cohda Wireless MK6 On-Board Unit (OBU). The OBU receives and filters incoming messages for TIMs, decodes the weather, hazard conditions and advisory speed elements and generates a warning message containing the advisory speed for the driver. This warning message is then rendered on an embedded HTML dashboard that presents the driver with a minimal display showing the warning message. 

\subsection{Testbed Description}

\begin{figure}[htbp]
  \centering
  \includegraphics[width=\linewidth]{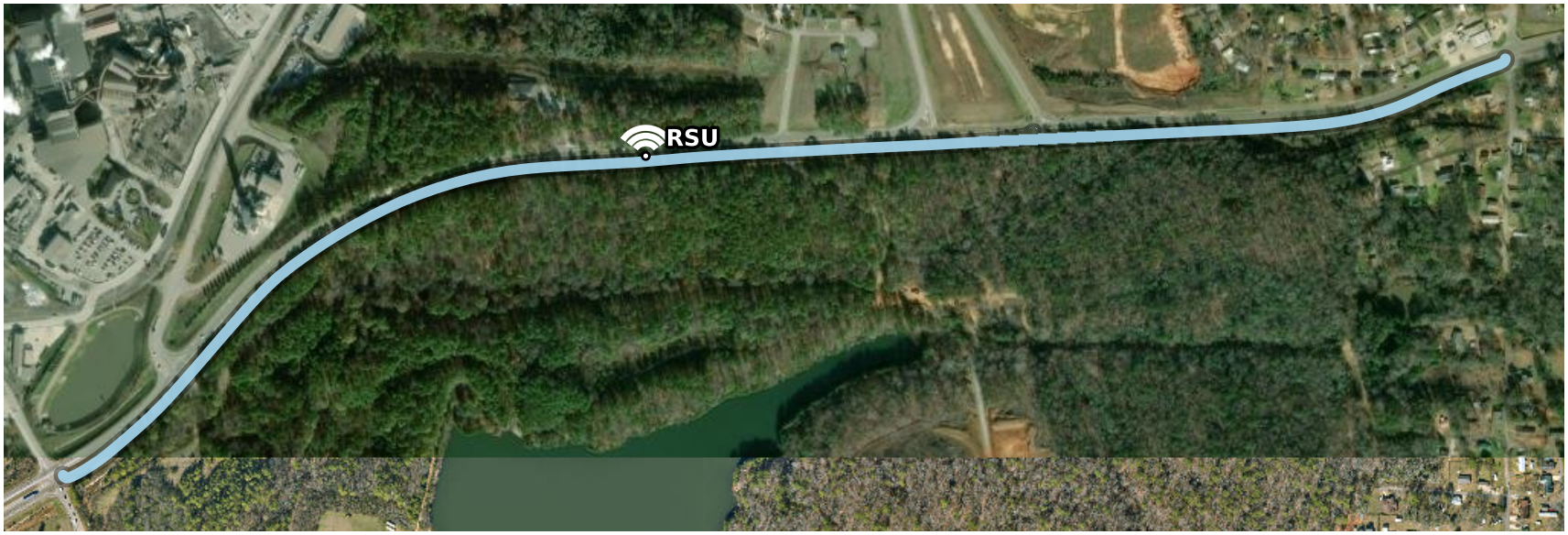}
  \caption{Satellite View of Testbed Location}\label{fig:testbed}
\end{figure}

The C-V2X-enabled HWSA was deployed on a two-lane roadway along the Jack Warner Parkway NE in Tuscaloosa, Alabama, United States. The stationary roadside infrastructure consisted of the sensors, the edge computing unit, and the roadside communication unit, which were placed on a median along the Jack Warner Parkway. The placement of the roadside infrastructure and the roadway along the testbed is shown in Figure ~\ref{fig:testbed}, with the blue line along the two-lane roadway displaying the range of the field test. The testbed is representative of a two-lane rural roadway with a regular influx of commercial motor vehicles and offers a suitable operating environment for the C-V2X-enabled system. The roadway's horizontal curvature and dense vegetation lining both sides provide an ideal environment for the deployment of a C-V2X-enabled advisory system. The presence of curvature and dense vegetation removes direct line-of-sight communication between the RSU and the approaching connected vehicle, allowing the analysis of the range of communication and system behavior in rural  roadway scenarios. The traffic alongside the testbed is also observed to be diverse, containing a range of different vehicle types from passenger cars to commercial trucks. Finally, the opportunity for roadside mounting of sensors and RSU and the placement on the median fulfills the purpose of the testbed. 
\subsection{Roadside Infrastructure and In-Vehicle Setup}
\begin{figure}[htbp]
  \centering
  \includegraphics[width=\linewidth]{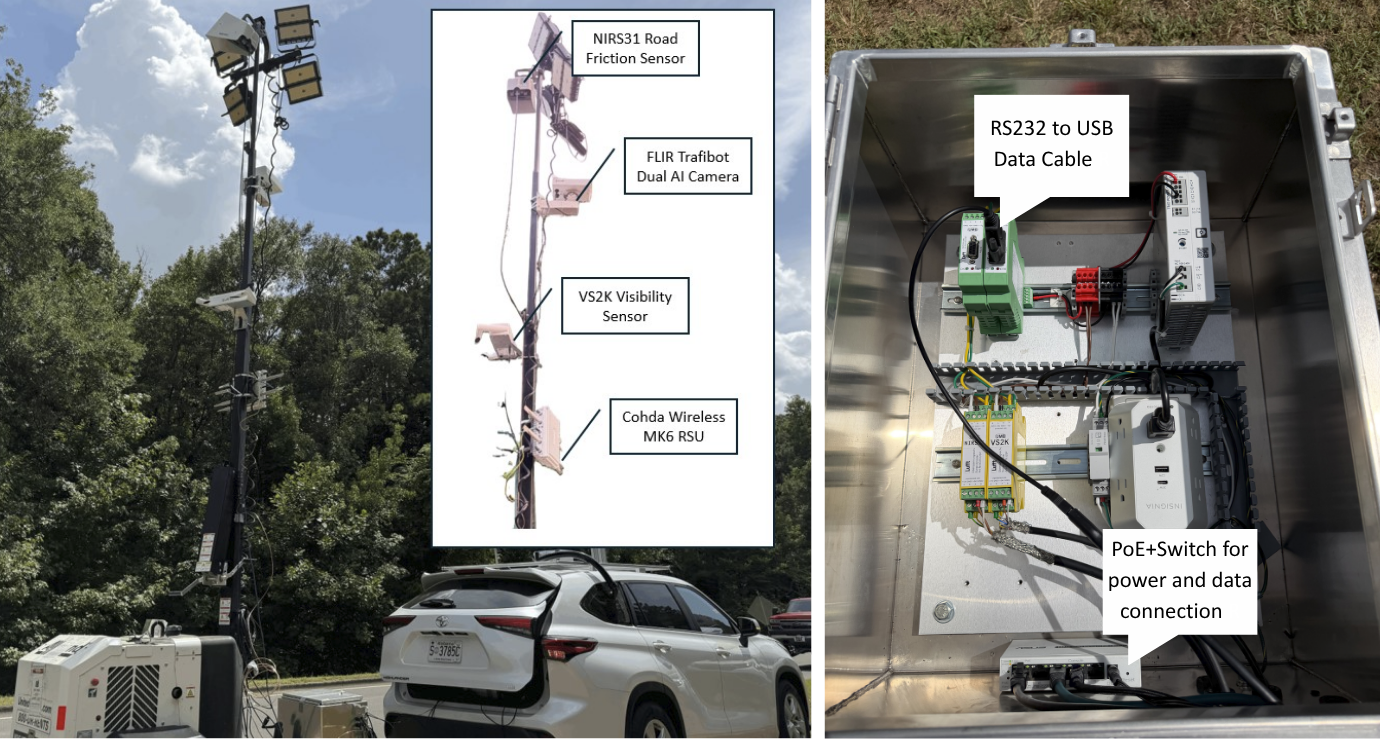}
  \caption{(a)Roadside infrastructure Setup, (b)Weather-protected NEMA enclosure for Road-friction Sensor and Visibility Sensor Connection}\label{fig:sensor_setup}
\end{figure}

The roadside infrastructure of the HWSA consists of three sensing platforms: an NIRS31 Non-Invasive Road Sensor, VS2k Visibility Sensor, and a Trafibot Dual AI Camera. Alongside the sensors, a Cohda Wireless MK6 Road Side Unit (RSU) was deployed for cellular vehicle-to-everything communication. Figure ~\ref{fig:sensor_setup}(a) provides an illustration of the installed system on a median on the testbed location. 

The non-invasive road sensor was used for measuring road surface friction value. The device measures road surface friction using optical spectroscopy and outputs a friction value between 0 and 1. The sensor is connected via an 8-pin plug-in terminal and a connection cable. The measured road friction value can be obtained via a serial interface in accordance with the UMB protocol. The visibility sensor determines the current visibility by means of measuring the intensity of scattered light using the principle of forward scattering. The measuring range of the visibility sensor is 10-2000m. The visibility sensor is also connected via an 8-pin screw-in connector and associated connection cable. The measured visibility value can be obtained via serial interface in accordance with the UMB protocol. Both the non-invasive road sensor and the visibility sensor is provided power through the electrical connection housed in the weather-protected NEMA enclosure as shown in Figure ~\ref{fig:sensor_setup}(b). The AC power provided is converted to DC and supplied to both of the sensors. Each sensor passes through an ISOCON-UMB converter and a dedicated surge protector, which protects the sensors from unintended current spikes. The sensors are connected to a UMB bus via the ISOCON-UMB converter for data communication. Data from both sensors are requested by the Intel NUC edge computer at approximately 1 Hz and read via RS232-to-USB serial communication. Both visibility and road sensor data were used to deduce visibility condition and road surface condition. Table~\ref{tab:sensors} lists the technical specifications of the roadside sensing devices.

\begin{table}[!ht]
  \caption{Specifications of the Roadside Sensors}\label{tab:sensors}
  \begin{center}
  \footnotesize
      \begin{tabular}{llll}
        \hline
        Specification & NIRS31 & VS2k & FLIR Trafibot \\
        \hline
        Sensor Type       & Non-invasive road sensor & Visibility Sensor    & Visual and Thermal camera \\
        Measurement       & Road surface friction    & Visibility distance  & Vehicle \& animal detection \\
        Range             & 0--1                     & 10--2000 m           & 300 m \\
        Data Interface    & RS232 to USB serial      & RS232 to USB serial  & RJ45 Ethernet via PoE+ Switch \\
        Mounting Height   & 19 feet                  & 7 feet               & 15 feet \\
        Power Consumption & 40 Watt                  & 10 Watt              & 12 Watt \\
        Operating Voltage & 24V DC                   & 24V DC               & 24V DC \\
        \hline
      \end{tabular}
  \end{center}
\end{table}

The FLIR Trafibot dual AI camera is equipped with both visual and thermal imaging alongside onboard AI-Detection and tracking pipeline. The camera streams vehicle detections, positions, speed, and class for specific events (stopped vehicle and slow-moving vehicle) at 10Hz rate over a WebSocket connection. A separate AI detection service based on CVEDIA-RT runs an animal detection pipeline for animal on roadway events. The camera is powered over a power-over-Ethernet connection via a PoE+ switch, which is housed within the weather-protected NEMA enclosure as shown in Figure ~\ref{fig:sensor_setup}(b). The power-over-Ethernet connection also provides the data communication with the edge computing unit for reading the detection streams and further computation. An Intel NUC11PHi7 edge computer was used as the computing unit for receiving all sensors' data and risk assessment calculation. The computer is equipped with an 11th Gen Intel Core i7 processor alongside 64 GB of RAM and runs a Windows 11 Pro operating system. The NUC performs as a bridge between the sensing unit and the communication unit. Every sensor measurement and detection is transmitted to the NUC, which, after computation, transfers the data to the RSU for broadcast. 

The roadside communication platform used in the system is the Cohda Wireless MK6 Road-Side Unit (RSU). The MK6 RSU carries Quecetel AG550Q module for C-V2X communication. The application processor in the RSU is an MX8QuadXPlus processor running a Debian-based Linux Operating System, which hosts the vehicle-to-everything protocol stack and user-developed applications. Timing and positioning of the RSU is provided by an onboard u-blox M9 GNSS receiver with concurrent support for four GNSS constellations (GPS, GLONASS, Galileo, BeiDou). The RSU enclosure has one power-over-Ethernet port via industrial M12 connector for both data and power connection and a set of RF antenna ports. It houses N-type connectors for all available radio interfaces including 2N type connector for C-V2X and 1N connector for GNSS antenna. The RSU unit operates over a temperature range of $-40^0C$ to $+74^0C$ and is powered via the PoE+Switch housed in the weather-protected NEMA enclosure. All the roadside sensors are mounted on a pole and deployed on a median along the testbed.  

\begin{figure}[htbp]
  \centering
  \includegraphics[width=\linewidth]{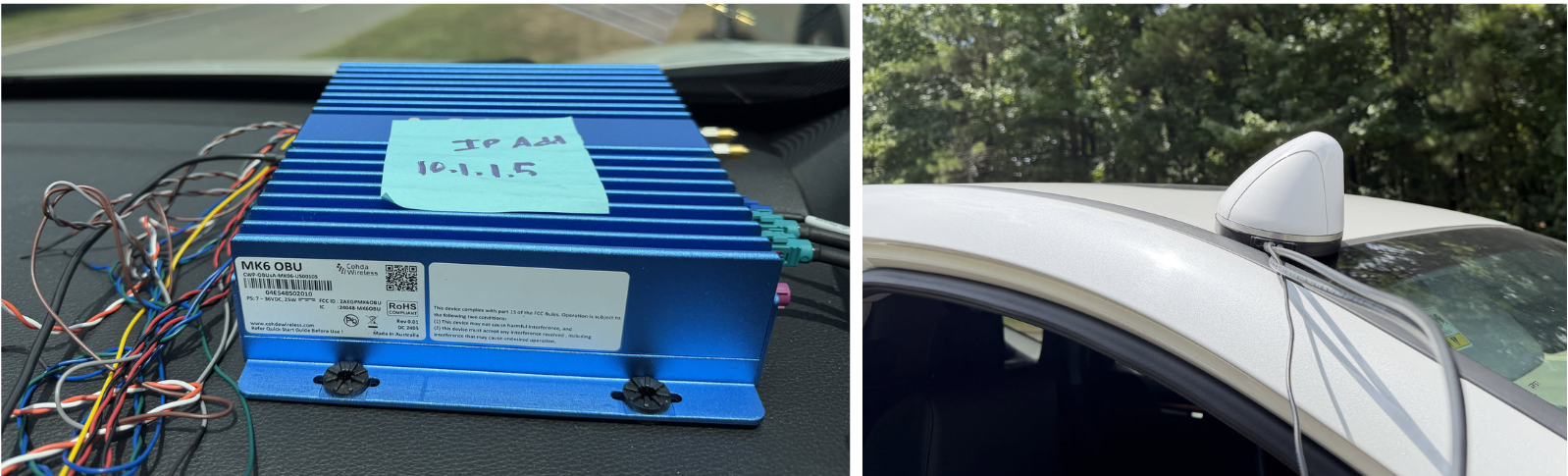}
  \caption{(a) In-Vehicle Setup of On-Board-Unit (OBU); and (b) C-V2X and GNSS Antenna of OBU}\label{fig:obu_setup}
\end{figure}

The communication setup used in this system is the Cohda Wireless MK6 On-Board-Unit (OBU), shown in Figure ~\ref{fig:obu_setup}. The MK6 OBU provides multiple radio technologies on a single carrier board. For C-V2X, the MK6  OBU uses a Quectel AG550Q module based on the Qualcomm SA515 platform, supporting C-V2X PC5 direct radio-to-radio communication as well as cellular connectivity via 5G NR (sub-6 GHz) with 4G LTE Cat 19/3G/2G fallback support. The application processor is an NXP i.MX8 QuadXPlus (8544 DMIPS) running a Debian-based embedded Linux operating system which hosts the vehicle-to-everything protocol stack and user-developed safety applications. The positioning and timing information is provided by an onboard u-blox M9 GNSS receiver with concurrent support for four satellite constellations (GPS, GLONASS, Galileo, BeiDou). The MK6 OBU enclosure houses FAKRA-type RF connectors for all available radio interfaces including two FAKRA-N connectors for C-V2X antennas and one FAKRA-C connector for GNSS. Communication interfaces include Gigabit Ethernet (RJ45), USB-C OTG, CAN-FD (up to 5Mbit/s), automotive Ethernet, GPIO inputs and a microSD card slot for data logging. The unit operates over a temperature range of $-40^0C$ to $+74^0C$ and is powered by an external $24V$ adaptor.

\subsection{Hazard Risk and Advisory Speed Computation}
The hazard warning and speed advisory system receives the roadside sensor measurements and converts the raw measurements into driver-facing warning and speed advisory through a real-time risk assessment pipeline executed on the edge computer. The pipeline follows the weather condition labeling, hazard detection, advisory speed, and risk computation method in real time. The road surface friction coefficient $\mu$ reported by the NIRS31 non-invasive road friction sensor is labeled Dry ($\mu\geq0.80$), Wet ($0.50\leq\mu\leq0.80$), Snow ($0.20\leq\mu\leq0.50$), or Ice ($\mu\leq0.20$). The visibility distance $S$ reported  by the VS2k visibility sensor is converted from meters to feet and labeled Clear ($S\geq6,562 ft$), Mist/Haze ($3,281 ft\leq S \leq6,562 ft$), Fog ($ 132 ft\leq S \leq3,281 ft$), or Dense Fog ($ S \leq132 ft$) condition. The classification of road surface friction and visibility distance into threshold-defined conditions have been adopted from previous studies.\cite{ortega2019visibility}\cite{wallman2001friction}. In parallel, the received vehicle coordinates from the FLIR Trafibot AI camera and animal detection pipeline are each converted to world coordinates relative to the camera. A detected vehicle is only classified as a slow-moving hazard once its detected speed has remained continuously below $30mph$ for at least 0.3s, and further reclassified as stopped vehicle hazard once its speed drops below $1mph$. A vehicle speed that never drops below $1mph$ but stays under the $30 mph$ threshold is classified as slow-moving hazard. Among all hazards active in a given cycle, the closest one by straight-line distance from the camera is selected, with any animal detected taking highest priority over vehicle hazards regardless of relative distance since the framework prioritizes the hazard requiring the most immediate attention from the drivers. 

The risk assessment framework determines an advisory speed from the environmental conditions and roadway hazards using the Nebraska DOT weather-responsive variable speed limit model (a variant of the FHWA model)\cite{saba2025infrastructure}. An effective sight distance is first computed following the equation~\ref{eq:eff_dis} bounding the raw VS2k measurement at the AASHTO Decision Sight Distance for Avoidance Maneuver A (rural stop), evaluated at the roadways posted speed $V_d$. The effective sign distance $S_{eff}$ and the labeled friction coefficient are then combined into a safe speed calculation formula following equation~\ref{eq:vsafe}. The speed $V_{safe}$ is bounded by the posted speed for the roadway, giving the final advisory speed $V_{adv}=min(V_{safe},V_d)$ If a slow-moving vehicle is detected then the advisory speed is further constrained by the slow-moving vehicle's own speed obtained from the camera feed.

\begin{equation}
\label{eq:eff_dis}
    S_{eff} = minS, DSD_A(V_d)
\end{equation}
\begin{equation}
V_{\text{safe}}
=
\frac{15}{22}
\left(
\frac{
-3.67
+
\sqrt{
13.47
+
\frac{0.12}{\mu}S_{\mathrm{eff}}
}
}{
\frac{0.06}{\mu}
}
\right)
\label{eq:vsafe}
\end{equation}

In parallel with the advisory speed calculation, the labeled friction and visibility conditions are looked up in a joint frictionxvisibility crash-probability table, built from a literature-derived crash rate database and normalized to $0-1$ scale. The procedure is explained in detail in \cite{saba2025infrastructure}. The resulting crash-probability is further used to calculate a risk score which ranges from (1-25) and mapped to one of five risk levels: Low (1-5), Medium-Low (6-10), Medium (11-15), High (16-20), or Extreme (21-25). The crash-probability calculation and risk quantification is further detailed in ~\cite{saba2025infrastructure}. At each cycle, the friction and visibility condition labels, the camera hazard condition, risk score, risk level, and the advisory speed are assembled into a single JSON object. This JSON payload is transmitted over a UDP socket to the RSU on a dedicated port (5700) where the information is further processed before C-V2X broadcast. 

\subsection{Roadside Advisory Traveler Information Message Creation and Broadcast}

\begin{figure}[htbp]
  \centering
  \includegraphics[width=0.45\linewidth]{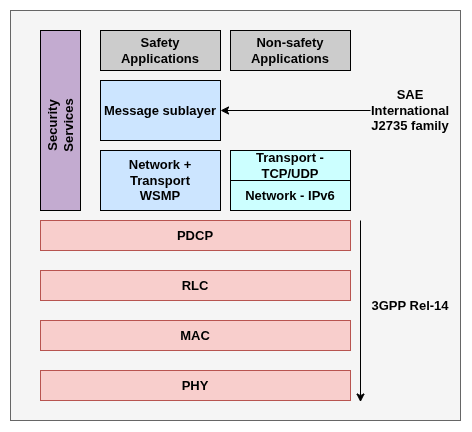}
  \caption{C-V2X PC5 Sidelink Protocol Stack}\label{fig:v2x_stack}
\end{figure}

In order to provide the incoming CMV drivers with the hazard and speed advisory information computed by the risk assessment pipeline, the Cohda Wireless MK6 Road-Side Unit (RSU) runs an IEEE 1609 (WAVE) and ETSI TC-ITS-compliant V2X protocol stack. The protocol stack is shown in Figure~\ref{fig:v2x_stack}.\cite{cv2xbook} The software stack of RSU is able to transmit and receive different SAE J2735 message sets over C-V2X PC5 sidelink at 5.9GHz frequency. The different message sets supported by the software stack are Basic Safety Message (BSM), Traveler Information Message (TIM), MAP and Signal Phase and Timing (SPaT) etc under the SAE J2735 message standards.\cite{SAE_J2540_2_2020} The RSU software stack is designed in such way that the same software and hardware stack can support different types of connected-vehicle applications by selecting the appropriate message type from the application layer of the protocol stack. When configured for C-V2X operation, the RSU transmits standard-compliant messages over the C-V2X PC5 sidelink interface at 5.9GHz. The application layer message is encoded following ASN.1 Unaligned Packet Encoding Rules (UPER) and encapsulated within the protocol stack as a WAVE Short Message Protocol (WSMP) dataframe including IEEE1609.2 security headers with ECDSA NIST P-256 signatures and broadcast to nearby vehicles.
\begin{figure}[htbp]
  \centering
  \includegraphics[width=\linewidth]{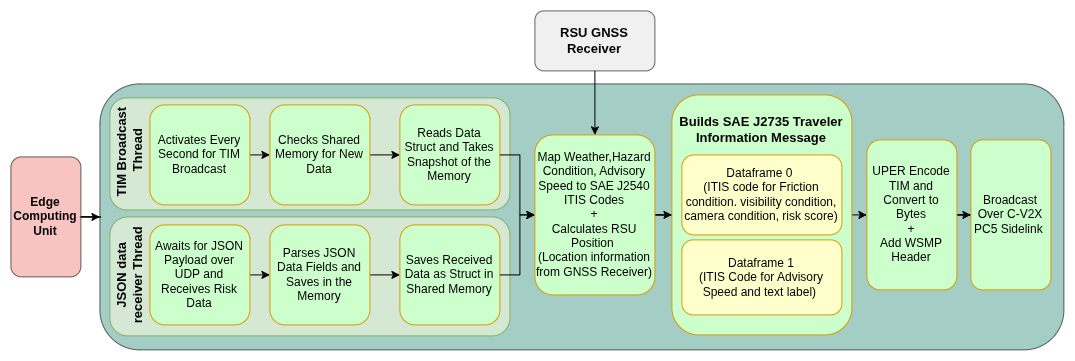}
  \caption{Workflow of Real-time Hazard Warning and Speed Advisory Message Generation and Broadcast}\label{fig:rsu_pipeline}
\end{figure}
For the HWSA system, the application layer of the software stack is repurposed to build and transmit advisory information packetized as Traveler Information Message (TIM). The Traveler Information Message is used to send different types of advisory information to equipped vehicles. TIM uses ITIS (International Traveler Information Systems) codes to send different information. ITIS is a standardized encoding system defined in SAE J2540 that maps common roadway conditions, weather conditions, hazards, and advisories to compact integer identifiers.\cite{SAE_J2540_2_2020} The application pipeline is depicted in the Figure~\ref{fig:rsu_pipeline} flow-chart. The algorithm begins with a UDP listener thread continuously listening on port 5700 for hazard and advisory information from the edge computing unit. The thread receives the hazard and advisory information as a JSON data packet calculated by the edge computing unit via UDP socket on port 5700. The list of information sent by the edge computing unit is listed in Table~\ref{tab:risk_payload}. The thread parses the JSON data packet fields for friction, visibility condition, hazard detected by camera, risk level and advisory speed information and writes them to a mutex-protected shared memory of the RSU. The application is followed by another thread, the TIM creation and broadcast thread, which is initiated every second to look for new hazard and advisory information. The TIM creation and broadcast thread activates once per second, takes a snapshot of the shared memory and verifies if the advisory information has been updated in the last three seconds. This checking mechanism prevents the RSU from broadcasting old advisory information from previous data packets. If the data packet is new, the thread proceeds to build and broadcast TIM; otherwise, it skips the cycle. The TIM is constructed as a two-dataframe SAE J2735 Traveler Information Message; the content of TIM is summarized in Table~\ref{tab:tim_elements}. Frame 0 contains advisory content in fixed order - friction, visibility, camera hazard condition and risk level. The ITIS codes corresponding to different weather, hazard condition and risk level is listed in table~\ref{tab:itis}. Frame 1 contains the advisory speed computed by the edge computing unit, encoded as ITIS code $12544+speed in mph$, paired with a short human-readable text label (e.g. ADV:35mph). The ITIS code $12544$ corresponds to the numeral 0. The two data frames are partitioned in such a way that Frame 0 conveys the environmental and hazard context while Frame 1 conveys the actionable speed instruction. Altogether, they carry all the information needed to assist drivers without extending the standard schema. The timestamp field is populated by calculating the current elapsed number of minutes derived from the RSU's GNSS receiver, and the location information of the RSU is embedded in the anchor field within Frame 0. The message priority and duration is derived from the risk score. The higher the risk score, the higher the priority and TIM duration. The completed TIM data packet is then UPER-encoded and transmitted as a WSMP frame under PSID $0x8002$. 

\begin{table}[!ht]
  \caption{Information transmitted from the edge computing unit to the RSU.}\label{tab:risk_payload}
  \begin{center}
  \footnotesize
    \begin{tabular}{p{4.5cm} p{7.5cm}}
      \hline
      Name & Value \\
      \hline
      Friction condition   & dry / wet / snow / ice \\
      Visibility condition & clear / mist-haze / fog / dense fog \\
      Camera hazard        & No hazard / stopped veh / slow moving veh / animal crossing \\
      Risk score           & 0--25 \\
      Risk level           & low / med-low / medium / high / extreme \\
      Advisory speed       & speed value in mph \\
      \hline
    \end{tabular}
  \end{center}
\end{table}

\begin{table}[!ht]
  \caption{SAE J2735 \texttt{TravelerInformation} (TIM) elements populated by the roadside advisory application.}\label{tab:tim_elements}
  \begin{center}
    \footnotesize
    \begin{tabular}{p{0.1\linewidth} p{0.15\linewidth} p{0.4\linewidth} p{0.2\linewidth}}
      \hline
      Section & Field & Value & Information source \\
      \hline
      Message header
        & \texttt{msgCnt}    & (0--127) rolling counter & --- \\
        & \texttt{timeStamp} & Minute-of-the-year & RSU GNSS receiver \\
      \hline
      Frame 0 -- advisory
        & \texttt{frameType}            & \texttt{advisory} & --- \\
        & \texttt{priority}             & Derived from risk score (0--7) & Edge Computing Unit \\
        & \texttt{durationTime}         & Derived from risk score & Edge Computing Unit \\
        & \texttt{regions.anchor}       & RSU position (latitude / longitude) & RSU GNSS receiver \\
        & \texttt{advisory[0]}  & ITIS code --- friction condition (Dry / Wet / Snow / Ice) & Edge Computing Unit \\
        & \texttt{advisory[1]}  & ITIS code --- visibility condition (Clear / Mist-Haze / Fog / Dense Fog) & Edge Computing Unit \\
        & \texttt{advisory[2]}  & ITIS code --- camera/hazard condition (None / Stopped / Slow / Animal) & Edge Computing Unit \\
        & \texttt{advisory[3]}  & ITIS code --- risk level (Low / Med-Low / Medium / High / Extreme) & Edge Computing Unit \\
      \hline
      Frame 1 -- speedLimit
        & \texttt{speedLimit}   & ITIS code 12544 + advisory speed (mph) + human-readable text label (e.g.\ ``ADV: 35 MPH'') & Edge Computing Unit \\
      \hline
    \end{tabular}
  \end{center}
\end{table}

\begin{table}[!ht]
  \caption{ITIS code assignment for the four Frame 0 advisory slots.}\label{tab:itis}
  \begin{center}
  \footnotesize
    \begin{tabular}{clll}
      \hline
      Slot & Condition & ITIS code & Meaning \\
      \hline
      0 & Friction   & 4620 / 5895 / 4868 / 5908 & Dry / Wet / Snow / Ice \\
      1 & Visibility & 4617 / 5381 / 5378 / 5377 & Clear / Mist-Haze / Fog / Dense Fog \\
      2 & Hazard     & 379 / 532 / 2052 / 1290   & None / Stopped / Slow / Animal \\
      3 & Risk level & 6913--6917                & Low / Med-Low / Medium / High / Extreme \\
      \hline
    \end{tabular}
  \end{center}
\end{table}

\subsection{Vehicle-side Decoding and Driver Advisory Display}
\begin{figure}[htbp]
  \centering
  \includegraphics[width=\linewidth]{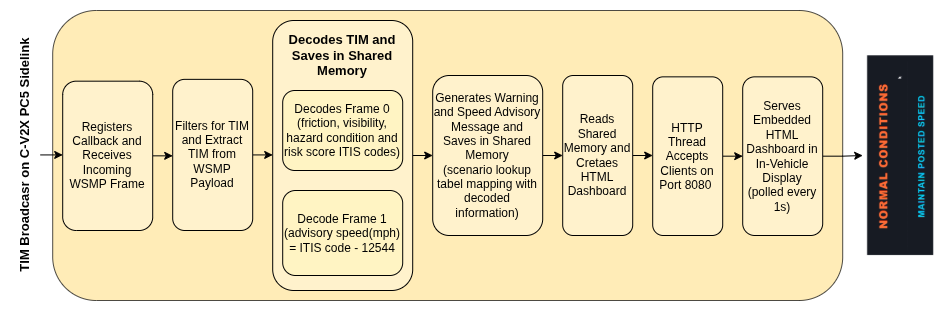}
  \caption{Workflow for Real-time Vehicle-side Decoding and Creation of Driver-facing Display}\label{fig:obu_workflow}
\end{figure}
\begin{table}[!ht]
  \caption{Scenario-to-message lookup used to generate the driver-facing advisory message.}\label{tab:message_gen}
  \begin{center}
    \footnotesize
    \begin{tabular}{p{0.15\linewidth} p{0.05\linewidth} p{0.1\linewidth} | p{0.25\linewidth} p{0.3\linewidth}}
      \hline
      Camera Detected Hazard & Friction Condition & Visibility Condition & Warning message & Speed Advisory Message \\
      \hline
      No Hazard & Dry  & Clear     & NORMAL CONDITIONS & MAINTAIN POSTED SPEED. \\
      No Hazard & Dry  & Mist/Haze & HAZE AHEAD        & REDUCE SPEED TO \{spd\} MPH. \\
      No Hazard & Dry  & Fog       & FOG AHEAD         & REDUCE SPEED TO \{spd\} MPH. \\
      No Hazard & Dry  & Dense Fog & DENSE FOG AHEAD   & REDUCE SPEED TO \{spd\} MPH. \\
      No Hazard & Wet  & Clear     & WET ROAD AHEAD    & REDUCE SPEED TO \{spd\} MPH. \\
      No Hazard & Wet  & Mist/Haze & HAZE CONDITIONS   & REDUCE SPEED TO \{spd\} MPH. \\
      No Hazard & Wet  & Fog       & FOG AHEAD         & REDUCE SPEED TO \{spd\} MPH. \\
      No Hazard & Wet  & Dense Fog & DENSE FOG AHEAD   & REDUCE SPEED TO \{spd\} MPH. \\
      No Hazard & Snow & Clear     & SNOWY ROAD AHEAD  & REDUCE SPEED TO \{spd\} MPH. \\
      No Hazard & Snow & Mist/Haze & SNOWY ROAD AHEAD  & REDUCE SPEED TO \{spd\} MPH. \\
      No Hazard & Snow & Fog       & FOG AHEAD         & REDUCE SPEED TO \{spd\} MPH. \\
      No Hazard & Snow & Dense Fog & DENSE FOG AHEAD   & REDUCE SPEED TO \{spd\} MPH. \\
      No Hazard & Ice  & Clear     & BLACK ICE AHEAD   & REDUCE SPEED TO \{spd\} MPH. \\
      No Hazard & Ice  & Mist/Haze & BLACK ICE AHEAD   & REDUCE SPEED TO \{spd\} MPH. \\
      No Hazard & Ice  & Fog       & BLACK ICE AHEAD   & REDUCE SPEED TO \{spd\} MPH. \\
      No Hazard & Ice  & Dense Fog & BLACK ICE AHEAD   & REDUCE SPEED TO \{spd\} MPH. \\
      Stopped Vehicle & any & any & STOPPED VEHICLE AHEAD. & PREPARE TO STOP.\\
      Animal Crossing & any & any & ANIMAL CROSSING AHEAD. & PREPARE TO STOP. \\
      Slow  Moving Vehicle  & any & any & SLOW MOVING VEHICLE AHEAD.  & REDUCE SPEED TO \{spd\} MPH. \\
      \hline
    \end{tabular}
  \end{center}
\end{table}

\begin{figure}[ht]
  \centering
  \includegraphics[width=0.7\linewidth]{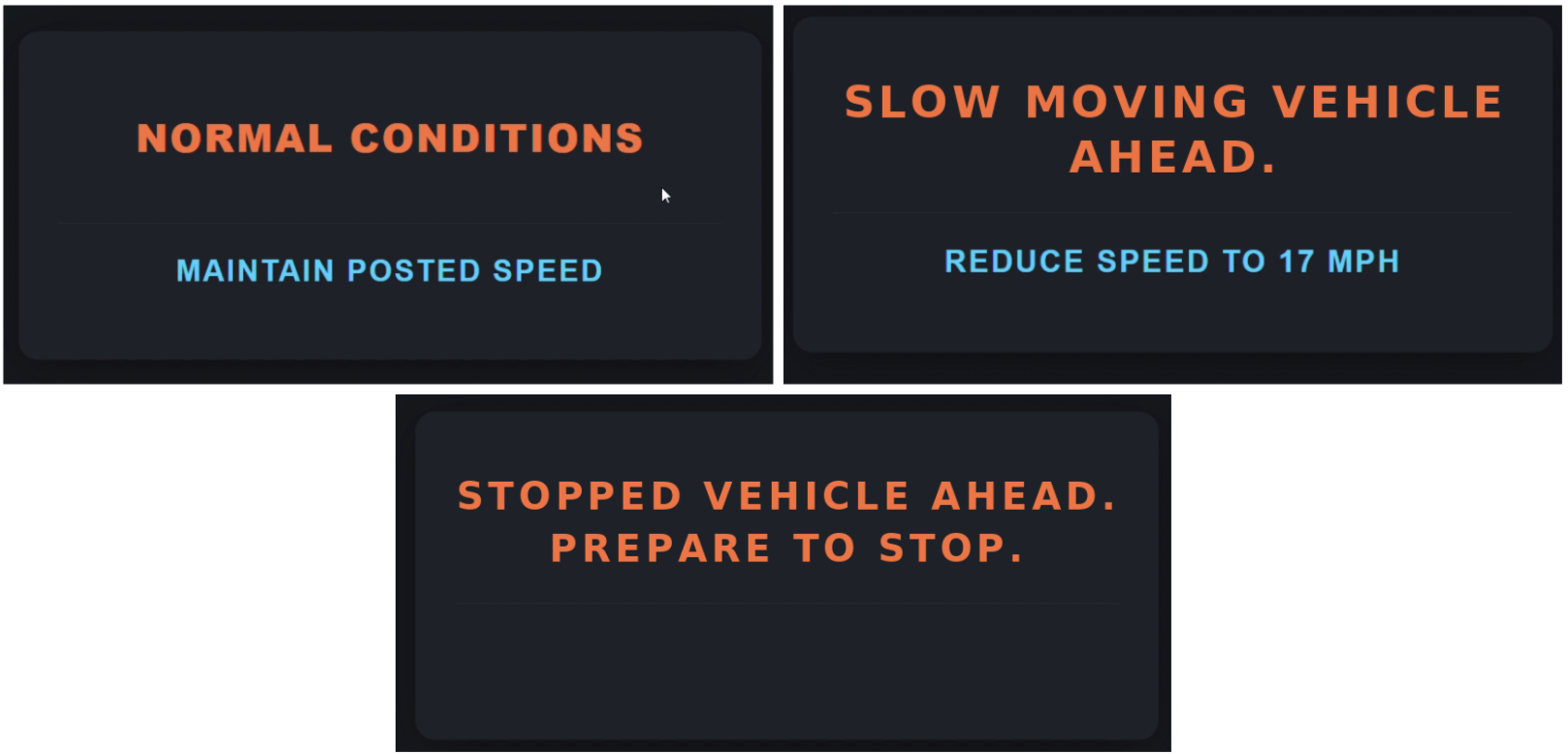}
  \caption{Display Shown to the Driver}\label{fig:display}
\end{figure}

The in-vehicle setup consists of the Cohda Wireless MK6 On-Board Unit (OBU) and a driver-facing display shown in the laptop screen. The OBU runs the same software stack as the RSU implementing the V2X protocol stack. The software stack is able to transmit and receive standard-compliant messages under SAE J2735. The software stack was extended by adding a receiver and decoder section to the existing application specifically for the purpose of receiving and decoding the broadcast TIM. The entire flow of the receiving application is shown in Figure~\ref{fig:obu_workflow}. As the TIM is sent over the air as a WSMP (WAVE Short Message Protocol) data packet, the receiving side registers a callback with the underlying V2X stack that is invoked for every incoming WSMP frame. The receiving pipeline filters for TIM and discards any other message types before decoding. For each received TIM data packet, the receiver reverses the encoding performed before broadcast. It decodes the four ITIS codes from Frame 0 which represents the friction, visibility, camera hazard condition and risk level as well as decodes the advisory speed from Frame 1 by subtracting the SAE J2540 offset of 12544 from the transmitted code. The decoded weather and hazard condition and the advisory speed are saved in the memory. The decoded information is passed through a scenario lookup table to generate a two-sentence driver display message. Messages generated based on different weather or hazard conditions are listed in Table~\ref{tab:message_gen}. The first sentence describes the hazard or weather condition, and the second sentence instructs the driver with an advisory speed information. Any hazard detected by the camera is given priority over weather conditions, and the message is organized to warn the driver about the impending hazard. The speed advisory message suggests an advisory speed calculated from the risk assessment algorithm in the edge computing unit. An independent thread initiates an embedded HTTP server, listens on port 8080, accepts the client, and renders an HTML page with the advisory information for the driver. The display is refreshed every second to show updated advisory in real-time rather than a static one-time message. Example of the display is shown in Figure~\ref{fig:display}.

\subsection{Evaluation Framework}
\label{subsec:eval-frame}
The successful deployment of a C-V2X-enabled hazard warning and speed advisory system (HWSA)for CMV drivers depends on the fulfillment of different requirements. Firstly, the system must broadcast the intended messages over a reliable communication range. For different connected vehicle safety applications utilizing Vehicle-to-Infrastructure (V2I) or Infrastructure-to-Vehicle (I2V) communication, the minimum required communication range for C-V2X applications is $150-300m$.\cite{cv2xbook} Reliable reception validated by over $90\%$ Packet Delivery ratio (PDR) within this communication range is expected in C-V2X enabled advisory systems.\cite{licv2x-urban} Secondly, since the packet delivery ratio changes with distance, it is evaluated not over a single number, but as a function of distance, since the moving vehicle's range and the surrounding radio wave propagation environment change continuously, affecting the packet delivery ratio. The evaluation over a range of distances allows the analysis of how packet delivery ratio changes with distance and how it affects the efficacy of the advisory system. Finally, a safety-relevant V2I or I2V application must arrive within a maximum allowable time budget specified by latency. The maximum allowable latency for different safety-related connected vehicle applications is 100ms.\cite{cv2xbook} 

\begin{figure}[htbp]
  \centering
  \includegraphics[width=0.4\linewidth,height=0.4\textwidth]{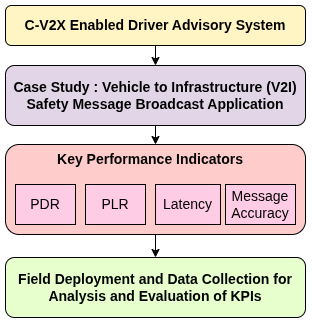}
  \caption{Evaluation Framework}\label{fig:eval}
\end{figure}

These requirements motivate the selection of Key Performance Indicators (KPI) for the HWSA. The evaluation framework is shown in Figure~\ref{fig:eval}. The KPIs selected for this system are Packet Delivery ratio (PDR), Packet Loss Ratio (PLR), latency, and content accuracy. PDR is the proportion of messages successfully received from a specific transmitter relative to the total number of messages transmitted over a specific distance. The PDR is calculated using equation~\ref{pdr} for a distance interval of $20m$. The PLR is the complement of PDR, representing how many packets were lost during transmission for a distance interval. PLR is calculated by $PLR = 1- PDR$. The PLR was calculated over the entire range of the testbed to reflect the message reception rate at different locations of the testbed as the test vehicle moved from a farther location to a position closer to the roadside unit. Latency refers to the time gap, measured in milliseconds, between when a transmitter sends a message and when that same message arrives at the receiver. Latency is estimated using $T_{OBU}-T_{RSU}$, where $T_{OBU}$ is the time when a data packet is received by the OBU and $T_{RSU}$ is the time when that packet was transmitted by the RSU. The packets were matched by the $msgCnt$ field in TIM. Finally, the message content accuracy was calculated for each field ( friction, visibility, hazard condition, risk-level, and advisory speed) of the TIM received by the OBU to each field of the data payload sent by the edge computing unit. 

\begin{align}
    PDR = \frac{N_{received}}{N_{transmitted}}
    \label{pdr}
\end{align}

Data from the OBU and RSU are separately logged as packet capture (PCAP) files via Ethernet cable for RSU and a USB-C cable for OBU for multiple test sessions. A PCAP file is a standard binary file format that records each network packet with its raw bytes and a microsecond-precision timestamp indicating the exact moment of capture at the network interface. The log files from the RSU and OBU contains the Tx, Rx pcaps, configuration, and raw GPS receiver capture in form of PCAP. The Tx pcap contains the transmitted TIM data packets transmitted by the RSU, and the Rx pcap contains the data packets received by the OBU. The GPS log files for both RSU and OBU contain the positioning information of the RSU and OBU. These Packet Captures can be visually inspected using Wireshark, an open-source network protocol analyzer equipped with a proprietary Cohda Wireless plugin to view each decoded SAE J2735 message field in a human-readable view. However, the plugin-based inspection does not allow batch extraction and analysis of the hundreds of data packets collected in multiple test sessions. Therefore, a Python extraction script was built to extract the TIM data packets. Another Python script was created to extract the GPS information from the GPS log files, which extracts the position, velocity, and timing solution of the RSU and the OBU. KPI analysis was done based on the derived trajectory and speed profile of the OBU. Since the vehicle equipped with OBU had a varied speed along $0-60 mph$ over the course of different test sessions, the data packets were further divided into three frames of speed ranges $0-20 mph$, $20-40 mph$, and $40-60 mph$. The OBU trajectory and speed profile extracted from the GPS log of the OBU are used for the PDR and PLR calculation in relation to the distance from the RSU.

\section{Experiment and Analysis}
\begin{table}[!ht]
  \caption{C-V2X Radio Parameters for TIM Broadcast}\label{tab:tim_parameters}
  \begin{center}
  \footnotesize
      \begin{tabular}{ll}
        \hline
        \textbf{Parameter} & \textbf{Value} \\
        \hline
        PSID & 0x8002 (SAE J2735 TIM) \\
        Broadcast rate & 1 Hz \\
        Channel & 172 (5.9 GHz ITS band) \\
        Data rate & 6 Mbps \\
        Transmit power & 23 dBm \\
        WSMP channel-access priority & 2 (fixed, 0--7 scale) \\
        \hline
      \end{tabular}
  \end{center}
\end{table}

Field data for the experiment and analysis of the connected advisory system were collected during multiple test sessions with the roadside infrastructure placed on a median along the two-lane roadway testbed. During the test sessions, the RSU broadcast TIM continuously from a stationary position upon receiving hazard and advisory information from the roadside sensors and the edge computing unit. The location of the RSU is pointed in Figure~\ref{fig:testbed}. The OBU-equipped connected vehicle drove along the two-lane roadway for multiple passes ranging from a stationary position to a maximum distance of approximately 1.9-2.0 km, with the vehicle speed spanning $0-60$ mph. The OBU-equipped vehicle drives along both directions of the roadway during the tests. The left part of Figure~\ref{fig:testbed} represents the westbound direction while the right part of Figure~\ref{fig:testbed} represents the eastbound direction. V2I performance was evaluated by analysis of the KPIs mentioned in the Evaluation Framework subsection. The communication parameters for the C-V2X PC5 sidleink communication are listed in Table~\ref{tab:tim_elements}. 

\begin{figure}[h]
  \centering
  \includegraphics[width=\linewidth]{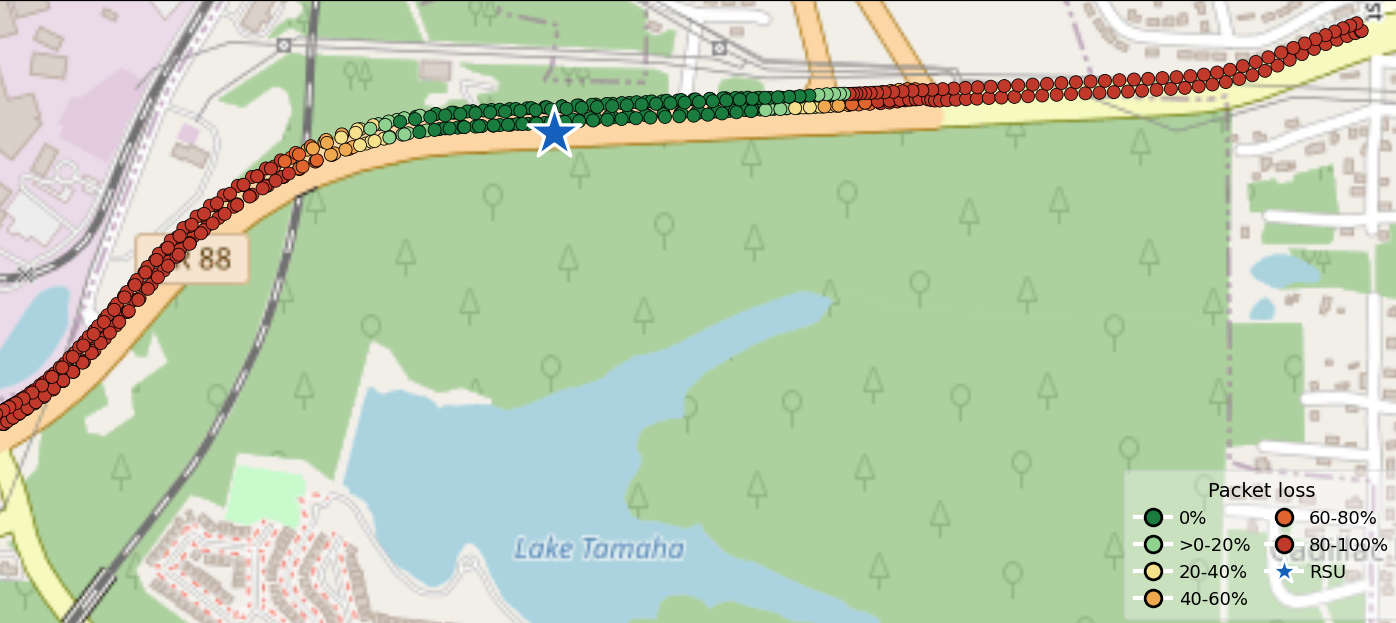}
  \caption{Packetloss Along the Testbed}\label{fig:plr_map}
\end{figure}

\begin{figure}[htbp]
  \centering
  \includegraphics[width=0.6\linewidth,height=0.4\textheight,
    keepaspectratio]{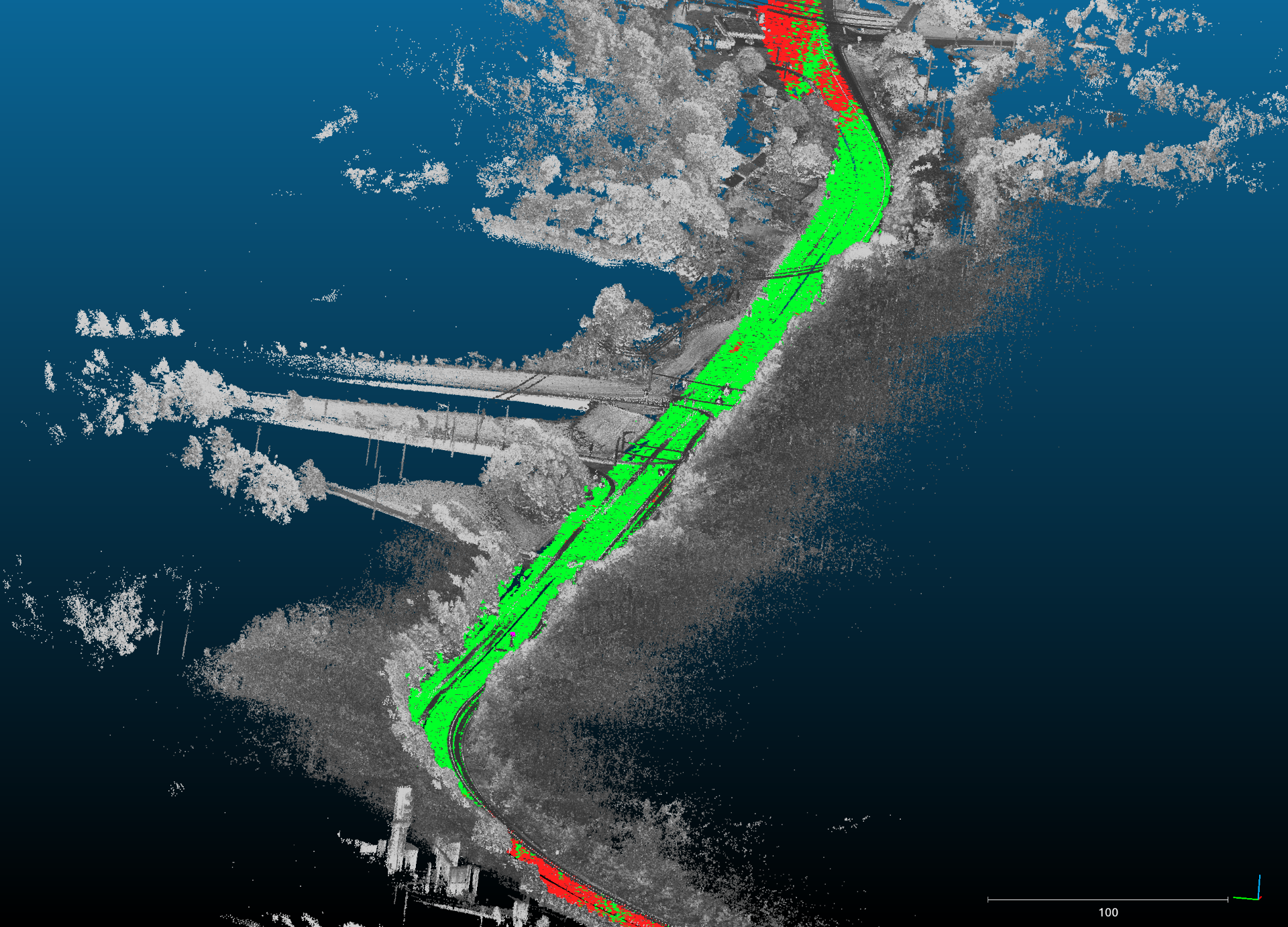}
  \caption{Lidar Map of the Testbed}\label{fig:lidar_map}
\end{figure}

Figure~\ref{fig:plr_map} introduces a map presenting the calculated packet-loss on the OBU side along the testbed. From the figure, it can be seen that the packet loss ratio is almost $0\%$ when the OBU is in the line-of-sight of the RSU. As the OBU moves further away from the RSU and goes beyond the line-of-sight distance, the reception drops and packet-loss increases. The line-of-sight and non-line-of-sight distance is further verified by 3D point cloud map generated from a Lidar during the test session. The 3D map obtained from the Lidar is shown in Figure~\ref{fig:lidar_map}. From the comparison of both figures, it can be observed that the reception is consistently strong in the westbound direction until the OBU reaches the horizontal curve present on the roadway. The presence of the horizontal curve and dense vegetation, as seen in Figure~\ref{fig:lidar_map}, attenuates the signal, and reception collapses to zero as packet loss increases to $100\%$ beyond the horizontal curve. Similarly, in the eastbound direction, the signal is strong and packet loss is close to $0\%$ as the OBU remains close to RSU. As the OBU moves away from the RSU, the reception keeps dropping and the OBU moves further away from the line-of-sight distance, the reception becomes zero. The dense vegetation along the roadway contributes to the signal attenuation beyond line-of-sight. 

\begin{figure}[h]
  \centering
  \includegraphics[width=0.7\linewidth,height=0.4\textheight,
    keepaspectratio]{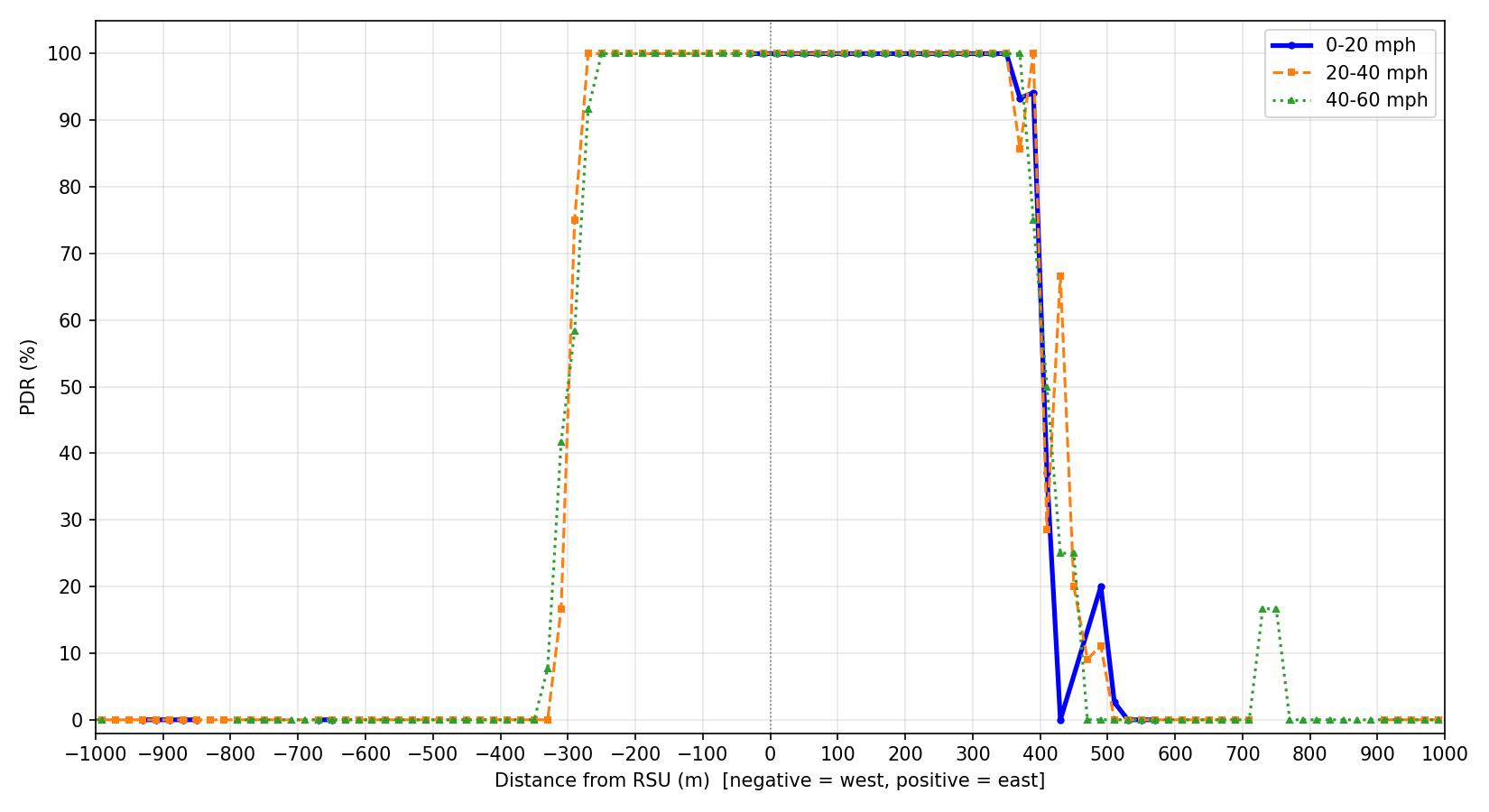}
  \caption{PDR vs Distance between RSU and OBU}\label{fig:pdr_distance}
\end{figure}

\begin{figure}[htbp]
  \centering
  \includegraphics[width=\linewidth]{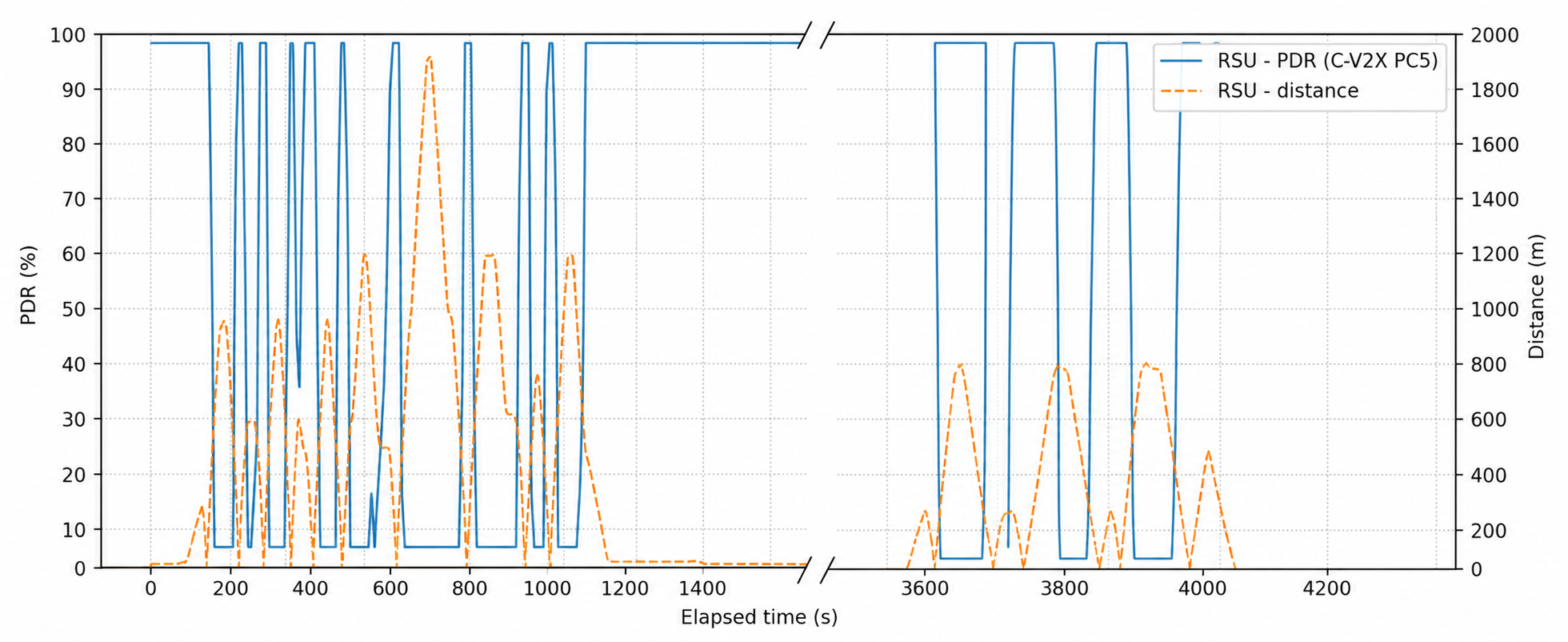}
  \caption{PDR vs Elapsed Time}\label{fig:pdr-time}
\end{figure}

Figure~\ref{fig:pdr_distance} shows the graph of PDR in relation to distance. Three separate curves are plot under the same figure to represent the effect of different speed ranges on the reception. The $0$ point represents the static position of the RSU, and the positive x-axis represents the eastbound side while the negative x-axis represents the westbound side. Since the speed range $0-20 mph$ represents the stationary position of the OBU vehicle during the test session, the curve for this speed range is clustered around the RSU position. It can be observed from the graph that message reception is not heavily influenced by different vehicle speeds; rather, distance and the presence of environmental factors like horizontal curves and dense flora contribute more to the packet delivery ratio. The OBU receives $100\%$ of all delivered packets up to $380m$ distance in the eastbound direction, after which the delivery ratio drops significantly. However, for all three speed ranges, the OBU continues to receive data packets up to approximately $ 500m$. On the westbound direction, the range is limited by the horizontal curve and the presence of trees along the roadway. Hence, a sharp drop in PDR is observed for all three speed ranges at around $280m$ in the westbound direction. The range of reliable communication in westbound direction is estimated to be around $320m$. In general, we can conclude the range of reliable V2I communication highly depends on the distance from the RSU and different environmental factors. Under different circumstances, we can obtain up to $500m$ of reliable communication range in PC5 sidelink. Figure~\ref{fig:pdr-time} presents the PDR in relation to time and distance from the RSU. This graph was created for one entire test session spanning approximately $70 min$ duration. During this test session, the OBU-equipped vehicle approaches the roadside infrastructure from the westbound direction and moves towards the eastbound direction, driving away from the RSU for multiple rounds. During these drives, it can be observed that,  the PDR increases consistently as the distance between the RSU and OBU decreases. This plot also validates the reliable communication range of around $500m$ as the PDR drops below $10\%$ after this distance. The gap in the plot from $1400s$ to $3200s$ represents the time when the test vehicle was idle beside the RSU location. 


\begin{figure}[h]
  \centering
  \includegraphics[width=0.72\linewidth,height=0.4\textwidth,keepaspectratio]{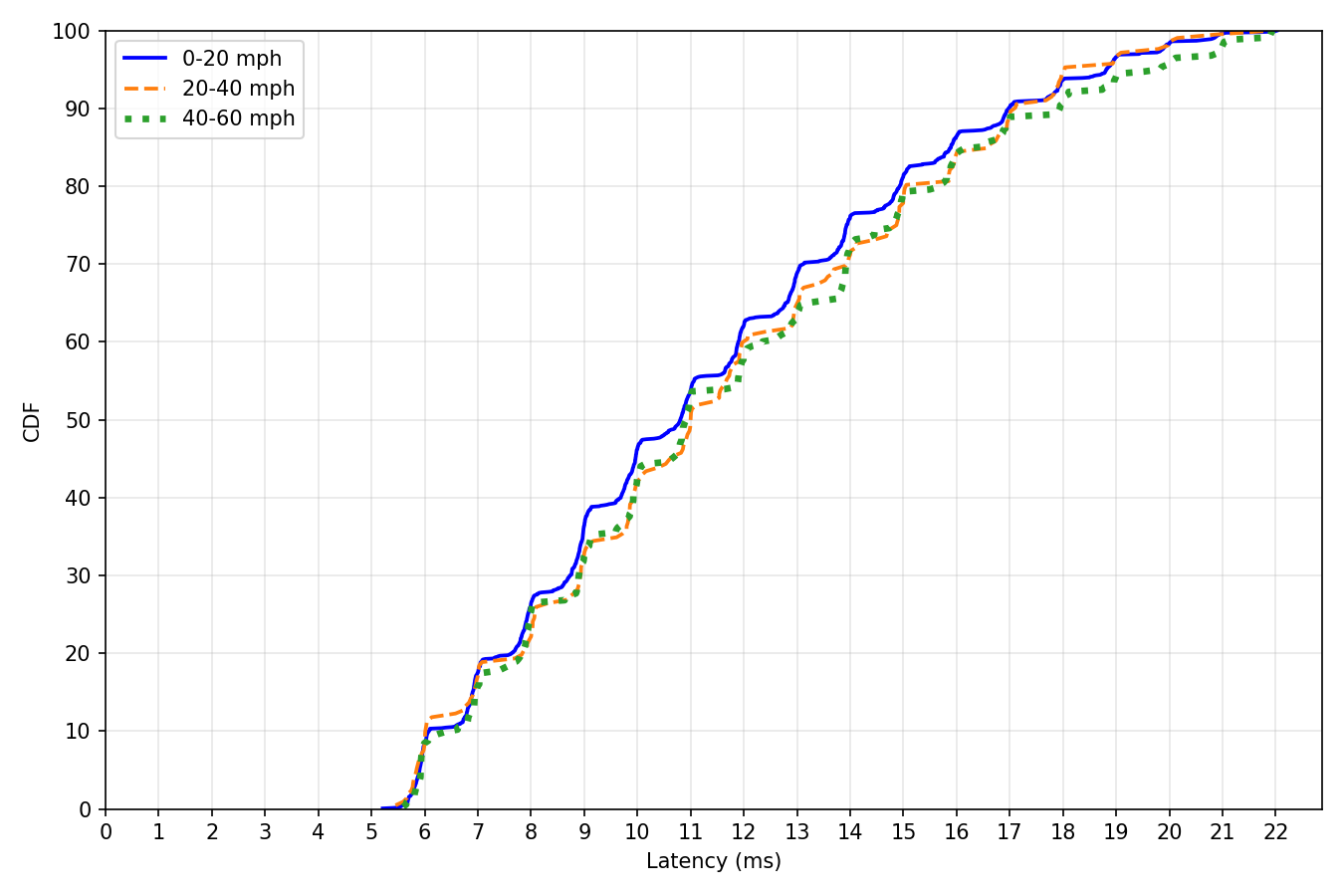}
  \caption{CDF of Communication Latency}\label{fig:latency}
\end{figure}

The following part of the advisory system analysis examines the latency occurring between the OBU and the RSU. Figure~\ref{fig:latency} presents the cumulative distribution function (CDF) of one-way message latency, disaggregated into three speed ranges of the OBU-equipped vehicle. The three different curves in the plot represent three different speed ranges. The corresponding latency statistics are reported in Table~\ref{tab:latency_speed}. From the figure, it can be observed that the vehicle speed does not prove to be an important factor in the latency as the three curves are very similar. As the $95th$ percentile reports, $95\%$ of all transmitted messages arrive within $20ms$ and no message in any speed range exceed $22ms$. These values are in order of magnitude below the $~100ms$ latency allowance for safety applications using V2I.\cite{cv2xbook} It can also be observed that, the latency is slightly higher for the $40-60 mph$ speed range and the $97th$ percentile reaches $19.4ms$, $19.1ms$, and $20.9ms$ for the $0-20 mph$, $20-40 mph$ and $40-60 mph$ speed range respectively. The tail end of the latency is importance since it gives the idea of how the overall data packets are arriving. 

\begin{table}[!ht]
  \caption{Latency Statistics by Vehicle Speed Range}\label{tab:latency_speed}
  \begin{center}
  \footnotesize
      \begin{tabular}{lrrrrr}
        \hline
        \textbf{Speed (mph)} & \textbf{p5} & \textbf{p50 (median)} & \textbf{Mean} & \textbf{p95} & \textbf{p97} \\
        \hline
        0--20  & 5.91 & 10.81 & 11.27 & 18.81 & 19.43 \\
        20--40 & 5.86 & 11.00 & 11.56 & 18.03 & 19.06 \\
        40--60 & 5.93 & 10.91 & 11.70 & 19.80 & 20.86 \\
        \hline
      \end{tabular}
  \end{center}
\end{table}

Lastly, analysis was performed to understand whether the delivered driver-facing advisory contains the correct information by analyzing whether the OBU decodes the same conditions the roadside risk assessment pipeline actually computed. For every data packet received by the OBU, the decoded friction, visibility, camera hazard condition, risk level, and advisory speed were compared against the risk pipeline output logged by the edge computing unit. The per-field accuracy as well as the total average accuracy is presented in Table~\ref{tab:tim_field_accuracy}. Overall, 99.96\% accuracy was achieved across all five fields, with a small number of mismatches in the camera hazard information field. The camera-hazard information mismatch coincided with the hazard actively transitioning (from no-hazard condition to slow-moving vehicle condition) within milliseconds, which rules out any encode/decode error in the communication pipeline. Rest of the four fields achieved $100\%$ accuracy. In general, speed is the least important factor, while distance and environmental conditions contribute to the successful operation of the advisory system. 

\begin{table}[!ht]
  \caption{Accuracy of Decoded TIM Fields}\label{tab:tim_field_accuracy}
  \begin{center}
  \footnotesize
      \begin{tabular}{lr}
        \hline
        \textbf{Field} & \textbf{Accuracy} \\
        \hline
        Friction condition      & 100.00\% \\
        Visibility condition    & 100.00\% \\
        Camera/hazard condition & 99.79\% \\
        Risk level              & 100.00\% \\
        Advisory speed (mph)    & 100.00\% \\
        \hline
        \textbf{Total} & \textbf{99.96\%} \\
        \hline
      \end{tabular}
  \end{center}
\end{table}

\section{Conclusion}\label{sec:build}
This paper presented the real-world deployment and evaluation of a hazard warning and speed advisory system that couples infrastructure-based sensing with C-V2X communication to warn CMV drivers of roadway weather and hazard conditions. The system utilizes road surface friction, visibility, and dual-modality camera sensing at a roadside edge computer to compute a probabilistic risk score and a physics-based advisory speed, encodes the result as a standards-compliant SAE J2735 Traveler Information Message, and broadcasts it over the C-V2X PC5 sidelink to an approaching vehicle, which decodes the message and renders a warning and speed advisory to the driver. This field deployments in which the speed advisory is computed in real time at the roadside from a set of independent sensors' data, rather than sourced from a centralized feed, and in which the correctness of that content is verified end to end from the sensor reading through to the message shown to the driver.

The field evaluation, conducted along a two-lane rural roadway across multiple test sessions, characterized the system against four performance indicators: packet delivery ratio, packet loss ratio, one-way latency, and message content accuracy. Reliable communication was achieved up to approximately 500 m, with reception governed primarily by distance and by roadside obstructions, such as horizontal curvature and dense vegetation, rather than by vehicle speed. One-way latency remained well within the 100 ms latency budget expected of safety-relevant V2I applications, with the 95th percentile below 20 ms across all speed ranges, and the decoded advisory matched the source sensor data with an overall accuracy of 99.96\%. Together, these results indicate that the C-V2X PC5 sidelink can support a real-time, sensor-actuated roadside advisory system under realistic rural roadway conditions.

Several directions remain open for future work. The current system doesn't convey the hazard location to the drivers, leaving the driver to infer proximity to the hazard. A natural extension is to pinpoint the hazard location and provide precise location-based hazard and advisory information so that the warning enables a better driver response. Future work will move towards a driver specific message generation tailored to individual driver's vehicle speed, heading and distance to the hazard. Extended deployment across a wider range of weather and hazard events would further establish the operational readiness of the system.

\section{Acknowledgments}
Claude Opus 4.8 was used for editorial purposes.  The authors reviewed and edited all AI-generated content and take full responsibility for the accuracy and integrity of the article.
\section*{AUTHOR CONTRIBUTIONS}
The authors confirm contribution to the paper as follows: 
study conception and design: Zakia Zaman, Suhala Rabab Saba, Sagar Dasgupta and Mizanur Rahman;
data collection: Zakia Zaman, Suhala Rabab Saba, Sagar Dasgupta and Mizanur Rahman;
analysis and interpretation of results: Zakia Zaman, Suhala Rabab Saba, Sagar Dasgupta, Md. Wasiul Haque and Mizanur Rahman; 
draft manuscript preparation: Zakia Zaman, Suhala Rabab Saba, Sagar Dasgupta and Mizanur Rahman;
funding acquisition and writing- review and editing: Mizanur Rahman, Nathan Huynh, Li Zhao, Mehmet C. Vuran, Qiang Liu and Eren Erman Ozguven.
All authors reviewed the results and approved the final version of the manuscript.

\section*{DECLARATION OF CONFLICTING INTERESTS}
The authors declare no conflicts of interest with any other entities or researchers.




\section*{FUNDING}
This material is based upon work supported by the Federal Motor Carrier Safety Administration under grant number: FM-MHP-0888. Any opinions, findings, conclusions, or recommendations expressed in this publication are those of the authors and do not necessarily reflect the view of the Federal Motor Carrier Safety Administration and/or the U.S. Department of Transportation.



\newpage
\bibliographystyle{trb}
\bibliography{trb_template}
\end{document}